\documentclass[intlimits,twoside,a4paper]{article}

\usepackage[utf8]{inputenc}

\usepackage[eqsecnum]{cmpj3}
\issue{2026}{29}{4}{43504}
\doinumber{10.5488/CMP.29.43504}
\title[The path integral method in a model of a chain of particles in a thermal bath]%
{The path integral method in a model of a chain of particles in a thermal bath}
\author[V. S. Yanishevskyi]{V. S. Yanishevskyi\orcid{0000-0002-0449-6686}\thanks{Email: \email{vasyl.s.yanishevskyi@lpnu.ua}.}}
\address{Lviv Polytechnic National University, 12 S. Bandera Str., 79013 Lviv, Ukraine
}


\date{Received 15 September 2026; revised 20 October 2026; accepted 30 October 2026; published 30 December 2026}

\begin{document}

\maketitle

\begin{abstract}
The path integral method is applied to the study of one-dimensional chains of particles in thermal baths. An expression is obtained for the conditional probability density of the chain particle variables in the form of a path integral over the variables of the thermal bath particles. Using the example of a harmonic chain of three particles, the covariance matrix of the system is found. In the long-time limit, the correlation matrix is written as the sum of two terms, the first of which is symmetric with respect to the bath temperatures, and the second is antisymmetric, which is consistent with the results of other works. For equal temperatures, the symmetric term determines the equilibrium Gibbs distribution in the system, while for different temperatures a nonequilibrium steady state takes place.
\printkeywords
%
%\pacs {05.40.Jc, 05.20.-y, 05.10.Gg}
\end{abstract}

\section*{Introduction}

Models of interacting balls connected by springs (harmonic oscillators) with two thermal baths (TB) occupy a significant place in nonequilibrium statistical mechanics as minimal models for nonequilibrium steady states. These models lie at the boundary between equilibrium and nonequilibrium statistical physics; they are simple enough for exact solution, at the same time possessing realistic properties. This model originated in polymer physics, in particular the Rouse model \cite{Rous53}, and was extended to nonequilibrium situations by introducing several TBs at different temperatures. Simple models admitting analytical solutions \cite{Leb99} allow for a better understanding of heat conduction in small objects, entropy production, and steady-state thermodynamics in general.

Typically, the minimal model consists of balls connected by springs and coupled to two TBs kept at different temperatures. The parameters for the ball-and-spring models are the spring stiffness coefficients, the TB temperatures, the particle masses, and the coefficients of frictional drag \cite{Tom06, Verl14}. As is known, a system of harmonic oscillators leads to linear equations of motion for the particles. Therefore, the probability distribution of the coordinates and velocities of the balls can be determined by solving the Lyapunov equation \cite{Risk89, Gard85}. The Lyapunov equation makes it possible to determine the covariance matrix, which specifies the Gaussian probability distribution \cite{Seif12, Bar15}. Minimal models of one and two particles were investigated using the Lyapunov method in reference~\cite{Thom25}. In article~\cite{Tu25}, a harmonic chain of \textit{N} particles was studied on the basis of the Lyapunov method, and the effective temperature for nonequilibrium steady states was determined.   

In \cite{Wu22}, the nonequilibrium equation of state of a harmonic chain connected to two TBs was studied, which splits into two parts: one has the form of an equilibrium equation of state with the average temperature of the two TBs, while the other depends on the temperature difference between the two TBs. Disordered harmonic chains of various lengths were also considered, and the heat flux was studied as a function of the number of oscillators in the chain \cite{Mats70}.

As we noted, the Lyapunov equation method is quite effective for studying minimal models. However, the Lyapunov method is limited to harmonic linear chains, since in this case the Langevin equations (equations of motion) are linear. For Langevin equations with nonlinear terms, the Lyapunov equation method is not applicable. Therefore, it is of interest to also consider other methods for studying minimal models of statistical physics. Langevin equations, also known as stochastic differential equations (SDEs), are used in many fields of research: biology, financial engineering \cite{Yous26, Brau19, Corn26}. For solving stochastic differential equations, the path integral method is effective, which allows one to write the conditional probability density of the variables of an SDE system \cite{Yan25}. In the present work, this method is applied to an \textit{N}-particle chain, the end particles of which are in a TB. To use the known formula, the system of Langevin equations is reduced to the standard form with the help of fictitious stochastic terms. In the end, the variances of the fictitious terms are sent to zero. The resulting path integral for the conditional probability density is applied to a model of three particles.

\section{The path integral method for the problem of a linear chain in a TB}

Let us consider the Hamiltonian of a chain of interacting particles $H(\{x_i\}, \{p_i\}),\;i=(1\dots N)$, which is a function of their momenta (velocities), particle coordinates, particle parameters, and interactions.
The motion of the particles of the chain is determined by the Hamilton equations. In addition, the end particles of the chain are subject to the stochastic influence of the TBs. The equations for the coordinates of the chain particles have the same form for all particles of the chain, since they only specify the relation between the change in the particle coordinates and the particle velocities.
\begin{equation*}
	\begin{aligned}
		\frac{\rd x_i}{\rd t} = \frac{\partial H}{\partial p_i}, \quad i=(1,\dots,N).
	\end{aligned}
\end{equation*}
The influence of the TBs on the end particles of the chain is modelled by terms in the equations of motion of the particles:
\begin{align}\label{ham1N}
	\frac{\rd p_i}{\rd t} &= -\frac{\partial H}{\partial x_i}, \quad i=(2,\dots,N-1),\nonumber\\
	\frac{\rd p_1}{\rd t} &= -\frac{\partial H}{\partial x_1}-\gamma_1 v_1+m\sigma_1 \frac{\rd W_1(t)}{\rd t},\nonumber\\
	\frac{\rd p_N}{\rd t} &= -\frac{\partial H}{\partial x_N}-\gamma_N v_N+m\sigma_N \frac{\rd W_N(t)}{\rd t}.
\end{align}
Here, $v_1, v_N$ denote the velocities of the particles, $\rd W_1(t)$, $\rd W_N(t)$ are the increments of Brownian motions (Wiener processes), and $m$ is the mass of the particles. The following well-known properties hold for the increments:
\begin{equation*}
	\big<(\rd W)^2\big>=\rd t,\quad \big<\rd W\big>=0.
\end{equation*}
Here, the angle brackets $\left<\dots\right>$ denote averaging over the stochastic processes.
The second terms in equations \eqref{ham1N} for particles $1, N$ determine the thermal friction that decelerates the particles (dissipation of particle energy). A relation exists between the parameters $\gamma_1$, $\gamma_N$, $\sigma_1$, $\sigma_N$ of the TBs according to the fluctuation-dissipation theorem, which will be given below.
\par The last two equations in \eqref{ham1N} are the well-known SDEs, or Langevin equations. The first ${N-2}$ equations do not explicitly contain stochastic terms; they are affected by the TBs indirectly, through the interaction of the particles. In order to use the known formula for the conditional probability density for the variables of an SDE \cite{Yan25}, we introduce fictitious stochastic processes into the other equations of the system:
\begin{align*}
	\frac{\rd x_i}{\rd t}& = \frac{\partial H}{\partial p_i}+{\sigma_x}_i \frac{{\rd W_x}_i(t)}{\rd t},\quad i=\{1,\dots,N\}, \\
	\frac{\rd p_i}{\rd t}& = -\frac{\partial H}{\partial x_i}+m {\sigma_v}_i \frac{{\rd W_v}_i(t)}{\rd t},\;\quad  i=\{2,\dots,N-1\}.
\end{align*}
As a result, the system of SDEs takes the form:
\begin{align*}
	\rd x_i& = \frac{\partial H}{\partial p_i}\rd t+\sigma_i^x \rd W_i^x(t),\quad i=\{1,\dots,N\},\\
	\rd v_i& = -\dfrac1{m}\frac{\partial H}{\partial x_i}+\sigma_i^v \rd W_i^v(t),\quad  i=\{2,\dots,N-1\},\\
	\rd v_1 &= -\dfrac1{m}\frac{\partial H}{\partial x_1}-2\beta_1 v_1+\sigma_1 \rd W_1(t),\\
	\rd v_N &= -\dfrac1{m}\frac{\partial H}{\partial x_N}-2\beta_N v_N+\sigma_N \rd W_N(t).
\end{align*}
Here, $v_i={p_i}/{m}$ denote the velocities of the particles, $\beta_i={\gamma_i}/{2 m},\;i=\{1,2\}$, and all particles are also assumed to be identical. Next, in the path integral for the conditional probability density, we perform the limiting transition ${\sigma_x}_i\rightarrow0,\;i=\{1,\dots, N\}$, ${\sigma_v}_i\rightarrow0,\;i=\{2,\dots, N-1\}$ and obtain the required expression for the original system of equations.
\par For the resulting system, we use the solution for the conditional probability density of the system variables in the form of a path integral \cite{Yan25}
\begin{equation}\label{Kxv:xv}
	K(\mathbf{x},\mathbf{v},t)=\int \mathcal{D}\mu(\tau)\exp\Bigg[-\int_{t_0}^{t}L(\tau)\rd \tau\Bigg]
	\prod_{i=1}^{N}\delta\big(x_i-x_i(t)\big)\delta\big(v_i-v_i(t)\big).
\end{equation}
Here we denote
\begin{align*}
L(\tau){}=&\,\frac{1}{2}\sum_{i=1}^N\frac{\left[\xi_i(\tau)-v_i(\tau)\right]^2}{{\sigma_x}_i^2}+
\frac{1}{2}\sum_{i=2}^{N-1}\frac{\left[\nu_i(\tau)+\frac1{m}\frac{\partial H(\tau)}{\partial x_i}\right]^2}{{\sigma_v}_i^2}\\
&{}+\frac{1}{2}\sum_{i=\{1,N\}}\frac{\left[\nu_i(\tau)+\frac1{m}\frac{\partial H(\tau)}{\partial x_i}+2\beta_i v_i(\tau)\right]^2}{{\sigma_v}_i^2}
-\beta_1-\beta_N.
\end{align*}
The integration measure element is equal to
\begin{equation*}
\mathcal{D}\mu(\tau) =\prod_{i=1}^{N}\left[\prod_{\tau}\sqrt{\frac{\rd\tau}{2\piup}}\frac{\rd\xi_i(\tau)}{{\sigma_x}_i} \right]\left[\prod_{\tau}\sqrt{\frac{\rd\tau}{2\piup}}\frac{\rd{\nu}_i(\tau)}{{\sigma_v}_i} \right].
\end{equation*}
The coordinate and velocity variables of the particles are related to the integration variables by the formulas:
\begin{equation}\label{eq:xv}
	x_i(\tau) =x_i-\int_{\tau}^{t}\xi_i(\tau_1)\rd \tau_1,\quad v_i(\tau) =v_i-\int_{\tau}^{t}\nu_i(\tau_1)\textbf{}\rd \tau_1,\quad i\in\{1,\ldots, N\}.
\end{equation}
In the formula, we also introduce the notation for the vectors of particle coordinates and velocities $\mathbf{x}=\{x_1,x_2,\dots,x_N\}$, $\mathbf{v}=\{v_1,v_2,\dots,v_N\}$, for which the conditional probability density $K(\mathbf{x},\mathbf{v},t)$ is defined at time $t$. We also note that for the initial time moment $\tau=t_0$, equation \eqref{eq:xv} determines the relation to the initial coordinates and velocities of the particles:
\begin{equation*}
	{x_0}_i=x_i-\int_{t_0}^{t}\xi_i(\tau)\rd \tau,\quad {v_0}_i=v_i-\int_{t_0}^{t}\nu_i(\tau)\rd \tau,\quad i\in\{1,\ldots, N\}.
\end{equation*}
Taking formulas \eqref{eq:xv} into consideration, we also get: 
\begin{equation}\label{eq:xv}
	x_i(\tau) ={x_0}_i+\int_{t_0}^{\tau}\xi_i(\tau_1)\rd \tau_1,\quad v_i(\tau) ={v_0}_i+\int_{t_0}^{\tau}\nu_i(\tau_1)\rd \tau_1,\quad i\in\{1,\ldots, N\}.
\end{equation}
The quantities presented in delta functions $x_i(t),\, v_i(t)$ are also defined by formulas:
\begin{equation}\label{eq:xv}
	x_i(t) ={x_0}_i+\int_{t_0}^{t}\xi_i(\tau)\rd \tau,\quad v_i(t) ={v_0}_i+\int_{t_0}^{t}\nu_i(\tau)\rd \tau,\quad i\in\{1,\ldots, N\}.
\end{equation}
Thus, calculation of the functional integrals according to the variables of the particles \eqref{Kxv:xv} is based as a rule on solving the equations of motion for them at initial conditions, while the available delta functions point out that multiple of trajectories which cross the points $x_i$, $v_i$, $i\in\{1,\ldots, N\}$.

From the structure of the integral, it is seen that with respect to the variables $\xi_i$, $i\in\{1,\ldots, N\}$, for ${\sigma_x}_i\to 0$, $ i\in\{1,\ldots, N\}$, it is possible to carry out the integration on the basis of the equality
\begin{align}\label{sigmax0}
&\int \prod_{i=1}^{N}\prod_{\tau}\left[\sqrt{\frac{\rd\tau}{2\piup}}\frac{\rd\xi_i(\tau)}{{\sigma_x}_i}\right] \exp\left\{-\frac{1}{2}\int_{t_0}^{t}\sum_{i=1}^N\frac{\big[\xi_i(\tau)-v_i(\tau)\big]^2}{{{\sigma_x}_i}^2}\rd\tau\right\}\Big(\dots\Big)\nonumber \\ 
&\xrightarrow[{\sigma_x}_i\to 0]{}{\int\prod_{i=1}^{N}\prod_{\tau}\rd\xi_i(\tau)\delta\big(\xi_i(\tau)-v_i(\tau)\big)}\big(\dots\big).
\end{align}
The resulting product of delta functions \eqref{sigmax0} makes it possible to carry out the integration over the variables $\xi_i$, $i\in\{1,\ldots, N\}$, and for the conditional probability density, we obtain the expression
\begin{equation}\label{Kxv}
K(\mathbf{x},\mathbf{v},t)=\int \mathcal{D}_1\mu(\tau)\exp\Bigg[-\int_{t_0}^{t}L_1(\tau)\rd\tau\Bigg]
\prod_{i=1}^{N}\delta\big(x_i-x_i(t)\big)\delta\big(v_i-v_i(t)\big),
\end{equation}
where we denote
\begin{equation*}
L_1(\tau)=\frac{1}{2}\sum_{i=2}^{N-1}\frac{\left[\nu_i(\tau)+\frac1{m}\frac{\partial H(\tau)}{\partial x_i}\right]^2}{{{\sigma_v}_i}^2}+
\frac{1}{2}\sum_{i\in\{1,N\}}\frac{\left[\nu_i(\tau)+\frac1{m}\frac{\partial H(\tau)}{\partial x_i}+2\beta_i v_i(\tau)\right]^2}{{{\sigma_v}_i}^2}
-\beta_1-\beta_N,
\end{equation*}
and the integration measure element is equal to
\begin{equation*}
	\mathcal{D}_1\mu(\tau) =\prod_{i=1}^{N}\prod_{\tau}\left[\sqrt{\frac{\rd\tau}{2\piup}}\frac{\rd{\nu}_i(\tau)}{{\sigma_v}_i}\right].
\end{equation*}
Hence, equation \eqref{eq:xv} takes the form:
\begin{equation}\label{eq:xv2}
	x_i(\tau) =x_i-\int_{\tau}^{t}v_i(\tau_1)\rd \tau_1,\quad v_i(\tau) =v_i-\int_{\tau}^{t}\nu_i(\tau_1)\rd \tau_1,\quad i\in\{1,\ldots, N\}.
\end{equation}
From equations \eqref{eq:xv2} it follows that the integration variables in the path integral \eqref{Kxv} have the meaning of particle accelerations. This feature of path-integral methods in nonequilibrium statistical mechanics was noted in reference~\cite{Blaz97}.
We carry out the following transformations in the integral over $\nu_i$, $i\in\{2,\ldots, N-1\}$ for the particles of the chain, letting the fictitious variances ${\sigma_v}_i \rightarrow 0$, and we obtain
\begin{align*}
	&\int \prod_{i=2}^{N-1}\prod_{\tau}\left[\sqrt{\frac{\rd\tau}{2\piup}}\frac{\rd\nu_i(\tau)}{{\sigma_v}_i}\right] \exp\left\{-\frac{1}{2}\sum_{i\in\{1,N\}}\frac{\left[\nu_i(\tau)+\frac1{m}\frac{\partial H(\tau)}{\partial x_i}\right]^2}{{{\sigma_v}_i}^2}\right\}\Big(\dots\Big)\\
	&\xrightarrow[{\sigma_v}_i\to 0]{}{\int\prod_{i=2}^{N-1}\prod_{\tau}\rd\nu_i(\tau)\delta\left[\nu_i(\tau)+\frac1{m}\frac{\partial H(\tau)}{\partial x_i}\right]}\Big(\dots\Big).
\end{align*}	
We note that the derivatives of the Hamiltonian function are functionals of the variables according to formulas~\eqref{eq:xv2}. As a result, the formula for the conditional probability density takes the form: 
\begin{align}\label{Kxv2}
K(\mathbf{x},\mathbf{v},t)=&\int \mathcal{D}_2\mu(\tau)\exp\left[-\int_{t_0}^{t}L_2(\tau)\rd\tau\right]\left[\prod_{i=2}^{N-1}\prod_{\tau}\delta\left(\nu_i(\tau)+\frac1{m}\frac{\partial H(\tau)}{\partial x_i}\right)\right]\nonumber\\ 
&\times\prod_{i=1}^{N}\delta\big(x_i-x_i(t)\big)\delta\big(v_i-v_i(t)\big).
\end{align}
Here we denote:
\begin{align*}
	L_2(\tau)&=\frac{1}{2}\sum_{i\in\{1,N\}}\frac{\left[\nu_i(\tau)+\frac1{m}\frac{\partial H(\tau)}{\partial x_i}+2\beta_i v_i(\tau)\right]^2}{{\sigma_v}_i^2}
	-\beta_1-\beta_N,\\ 
	\mathcal{D}_2\mu(\tau)& =\prod_{\tau}\Bigg[\prod_{i\in\{1,N\}}\sqrt{\frac{\rd\tau}{2\piup}}\frac{\rd{\nu}_i(\tau)}{{\sigma_v}_i}\Bigg]\left[\prod_{i=2}^{N-1}\rd\nu_i(\tau)\right].
\end{align*}
Obviously, due to the presence of delta functions, the path integral over the variables $\nu_i$, $i\in\{2,\ldots, N-1\}$ in~\eqref{Kxv2} is localized on the trajectories that satisfy the equations:
\begin{equation}\label{x2}
	\nu_i(\tau)+\frac1{m}\frac{\partial H(\tau)}{\partial x_i}=0,\quad i\in\{2,\ldots, N-1\}.
\end{equation}
Equations \eqref{x2} determine the dynamics for the internal particles of the chain, for which the relation between the variables $\nu_i(\tau)=\ddot{x}_i(\tau),\,v_i(\tau)=\dot{x}_i(\tau),\, i\in\{2,\ldots, N-1\}$ also holds according to \eqref{eq:xv2}. We denote the solutions of equations \eqref{x2} by $\nu_i^0,\; i\in\{2,\ldots, N-1\}$, and in the integrals over $\nu_i,\; i\in\{2,\ldots, N-1\}$ we pass to new variables by means of the shifts:
\begin{equation*}
	\nu_i(\tau)\longrightarrow \nu_i^0(\tau)+\zeta_i(\tau),\quad i\in\{2,\ldots, N-1\}.
\end{equation*}
We expand the expression on the left-hand side of equation \eqref{x2} in a functional series around the solutions $\nu_i^0,\; i\in\{2,\ldots, N-1\}$, and we obtain:
\begin{align}\label{x2a}
	&\nu_i^0(\tau)+\zeta_i(\tau)+\frac1{m}\left.\frac{\partial H(\tau)}{\partial x_i}\right|_{\{\nu_i^0(\tau)\}}+\sum_{j=2}^{N-1}\frac1{m}\int_{t_0}^t\left.\frac{\partial^2 H(\tau)}{\partial x_i\partial x_j}\right|_{\{\nu_i^0(\tau)\}}\frac{\delta x_j(\tau)}{\delta \nu_j(\tau')}\zeta_j(\tau') \rd{\tau'}\nonumber\\
	&+\dots,\quad i\in\{2,\ldots, N-1\}.
\end{align}
It is obvious that the first and second terms in the sum are equal to zero, since they satisfy equation~\eqref{x2}. The formula also takes into account that ${\partial^2 H(\tau)}/{\partial x_i\partial v_j}\equiv0.$ For the functional derivative in~\eqref{x2a}, we obtain
\begin{equation*}
\frac{\delta x_j(\tau)}{\delta \nu_j(\tau')}=\theta(\tau-\tau')(\tau-\tau'),
\end{equation*}
where $\theta(\tau'-\tau)$ is the Heaviside function.\\
As a result, we represent the product of delta functions in the form
\begin{equation}\label{delta:K}
	\prod_{i=2}^{N-1}\prod_{\tau}\delta\Bigg(\zeta_i(\tau)+\sum_{j=2}^{N-1}\int_{t_0}^t K_{ij}(\tau,\tau')\,\zeta_j(\tau')\,\rd\tau'\Bigg),
\end{equation}
where
\begin{equation*}
	K_{ij}(\tau,\tau') = \frac{1}{m}\left.\frac{\partial^2 H(\tau)}{\partial x_i\partial x_j}\right|_{\nu_i^0(\tau)} (\tau'-\tau)\,\theta(\tau'-\tau).
\end{equation*}
The expressions in the arguments of the delta functions \eqref{delta:K} are linear transformations with a Volterra-type kernel $K$. The functional matrix of the kernel is triangular with zero elements on the diagonal, so the functional determinant $\operatorname{Det}(I+K)=1$. Therefore, expression \eqref{delta:K} reduces to the product of delta functions
\begin{equation*}
	\prod_{i=2}^{N-1}\prod_{\tau}\delta(\zeta_i(\tau)).
\end{equation*}
After integrating over the variables $\zeta_i(\tau)$, $i\in\{2,\ldots, N-1\}$, we obtain
\begin{equation}\label{Kxv3}
	K(\mathbf{x},\mathbf{v},t)=\int \mathcal{D}_0\mu(\tau)\exp\Bigg[-\int_{t_0}^{t}L_2(\tau)\rd\tau\Bigg]
	\prod_{i=1}^{N}\delta\big(x_i-x_i(t)\big)\delta\big(v_i-v_i(t)\big),
\end{equation}
where the measure element is given by the expression
\begin{equation*}
\mathcal{D}_0\mu(\tau)=\prod_{\tau}\prod_{i\in\{1,N\}}\sqrt{\frac{\rd\tau}{2\piup}}\frac{\rd{\nu}_i(\tau)}{{\sigma_v}_i}.
\end{equation*}
Formula \eqref{Kxv3} determines the sought solution of the problem. As can be seen, the path integral contains integration over two variables associated with the end particles that are in the TBs. The values of the variables in the delta functions $x_i(t)$, $v_i(t)$, ${i\in\{2,\ldots, N-1}\}$ are given by the solutions of equations that, obviously, also depend on the variables of the TB particles $\{1, N\}$.
   
\section{Model of a chain of three particles}

Let us consider the application of formula \eqref{Kxv3} to a model of three particles, whose Hamiltonian has the form:
\begin{equation*}
	H=\frac1{2}\sum_{i=1}^3 m v_i^2+\frac1{2} k x_1^2+\frac1{2}k(x_2-x_1)^2+\frac1{2}k(x_3-x_2)^2+\frac1{2}k x_3^2.
\end{equation*}
The springs of the end particles ($1, 3$) are considered fixed. As we already noted above, we first consider the solution of the equation of motion for particle ($2$) --- the internal particle of the chain:
\begin{equation}\label{eq:x2}
	m\ddot{x}_2(\tau) +2k x_2(\tau)= k(x_1(\tau)+x_3(\tau)).
\end{equation}
Here, the influence of the particles $x_1(\tau),\, x_3(\tau)$ is considered as an external perturbation. We introduce the notation for the frequency $\omega_0 = \sqrt{{2k}/{m}}$, and then we write equation \eqref{eq:x2} as
\begin{equation}\label{eq:x2a}
	\ddot{x}_2(\tau) + \omega_0^2\,x_2(\tau) = \frac1{2}\omega_0^2\big( x_1(\tau)+x_3(\tau)\big).
\end{equation}
We present the solution of \eqref{eq:x2a} for the initial conditions $x_2(t_0)={x_2}_0$,  $\dot{x}_2(t_0)={v_2}_0$ in the form:
\begin{equation}\label{sol:x2}
	x_2(\tau) ={x_2}_0(\tau)+ \frac1{2}\omega_0^2\int_{t_0}^{\tau} G(\tau-\tau')\,[ x_1(\tau')+x_3(\tau')]\,\rd\tau',
\end{equation}
where we denote:
\begin{align*}
&{x_2}_0(\tau)= {x_2}_0\cos\!\big[\omega_0(\tau-t_0)\big] + \frac{{v_2}_0}{\omega_0}\sin\!\big[\omega_0(\tau-t_0)\big],\nonumber\\
&G(\tau-\tau')= \frac{1}{\omega_0}\sin\!\big[\omega_0(\tau-\tau')\big]\,\theta(\tau-\tau').
\end{align*}
The velocity of particle $2$ is equal to the time derivative of \eqref{sol:x2}  
\begin{equation}\label{sol:v2}
	v_2(\tau)={\dot{x}_2}{}_0(\tau)+ \frac1{2}\omega_0^2\int_{t_0}^{\tau} \dot{G}(\tau-\tau')\,\big[x_1(\tau')+x_3(\tau')\big]\,\rd\tau'.
\end{equation}
We note that the solutions $x_2(\tau),\,v_2(\tau)$ appear in the arguments of the delta functions of formula~\eqref{Kxv3} (for the case of a chain of three particles) at the time moment $t$ of the considered interval of motion $\tau\in[t_0,\,t]$,
\begin{equation*}
	\delta\big(x_2-x_2(t)\big)\delta\big(v_2-v_2(t)\big).
\end{equation*}
Let us consider the expression for $L_2(\tau)$
\begin{equation}\label{L2:x2}
	L_2(\tau)=\frac1{2}\sum_{i\in\{1,3\}}\frac{1}{{\sigma_v}_i^2}\left[\nu_i(\tau)+\omega_0^2\,x_i(\tau)+2\beta\, v_i(\tau)-\frac1{2}\omega_0^2\,x_2(\tau)\right]^2-2\beta. 
\end{equation}
In this expression, the solution $x_2(\tau)$ found earlier \eqref{sol:x2} should be substituted.

We will carry out the calculation of the integrals in several steps. In particular, we first perform changes of variables in the integrals (see expression \eqref{L2:x2}):
\begin{align}\label{eq:13}
	&\ddot{x}_1(\tau)+\omega_0^2\, x_1(\tau)+2\beta\, \dot{x}_1(\tau)=q_1(\tau),\nonumber \\
	&\ddot{x}_3(\tau)+\omega_0^2\, x_3(\tau)+2\beta\, \dot{x}_3(\tau)=q_3(\tau).
\end{align}
Here, we have also used the relation between the variables $\nu_i(\tau)=\ddot{x}_i(\tau)$,  $v_i(\tau)=\dot{x}_i(\tau)$, $i\in\{1,3\}$.
We solve equation \eqref{eq:13} for the initial conditions $x_i(t_0)={x_i}_0$, $v_i(t_0)={v_i}_0$, $i\in\{1,3\}$, and obtain:
\begin{align}\label{sol:xi}
	&x_i(\tau)={x_i}_0(\tau)+\int_{t_0}^{\tau}G_1(\tau-\tau')q_i(\tau')\rd\tau', \nonumber\\
	&v_i(\tau)={\dot{x}_i}{}_0(\tau)+\int_{t_0}^{\tau}\dot{G}_1(\tau-\tau')q_i(\tau')\rd\tau',\nonumber\\
	&{x_i}_0(\tau)=\re^{-\beta(\tau-t_0)}\left\{{x_i}_0\cos[\Delta(\tau-t_0)]+({v_i}_0+\beta {x_i}_0)\frac{\sin[\Delta(\tau-t_0)]}{\Delta}\right\},\quad i\in\{1,3\},\nonumber\\
	&G_1(\tau)=\re^{-\beta \tau}\frac{\sin(\Delta \tau)}{\Delta},\quad  \Delta=\sqrt{\omega_0^2-\beta^2},\quad \omega_0>\beta.
\end{align}
The product of delta functions in the formula for the conditional probability density \eqref{Kxv3} will contain the above solutions for the coordinates and velocities of particles $(1, 3)$
\begin{equation*}
	\prod_{i\in\{1, 3\}}\delta\big(x_i-x_i(t)\big)\delta\big(v_i-v_i(t)\big).
\end{equation*}
The functional determinant corresponding to the change of variables is equal to $\exp(-2\beta(t-t_0))$ (see also \cite{Yan25}) and cancels with the corresponding term in $L_2(\tau)$ \eqref{L2:x2}. We note that the above solutions for particles $1, 3$ \eqref{sol:xi} should be substituted into the solution for particle $2$, see equations~\eqref{sol:x2}, \eqref{sol:v2}, which we write in the form:
\begin{align}\label{sol:x2a}
	\tilde{x}_2(\tau)& ={{\tilde{x}_2}{}}_0(\tau)+ \frac1{2}\omega_0^2\int_{t_0}^{\tau} \overline{G}_1(\tau-\tau')\, [q_1(\tau')+q_3(\tau')]\,\rd\tau',\nonumber\\
	\tilde{v}_2(\tau)&=\dot{\tilde{x}}_2(\tau).
\end{align}
Here we denote:
\begin{align*}
	&{{\tilde{x}_2}{}}_0(\tau)={x_2}_0(\tau)+\frac1{2}\omega_0^2\int_{t_0}^{\tau}G(\tau-\tau')[{x_1}_0(\tau')+{x_3}_0(\tau')]\rd\tau',\\
	& \overline{G}_1(\tau-\tau')=\int_{\tau'}^{\tau}G(\tau-\tau'')G_1(\tau''-\tau')\rd\tau''.
\end{align*}
As a result, after the indicated transformations, for the conditional probability density, we obtain
\begin{align}\label{Kxv4}
	K(\mathbf{x},\mathbf{v},t)=&\int \mathcal{D}_0\mu(\tau)\exp\Bigg[-\int_{t_0}^{t}L_2(\tau)d\tau\Bigg]
	\Bigg[\prod_{i=\{1,3\}}\delta\big(x_i-x_i(t)\big)\delta\big(v_i-v_i(t)\big)\Bigg]\nonumber\\
	&\times\delta\big(x_2-\tilde{x}_2(t)\big)\delta\big(v_2-\tilde{v}_2(t)\big).
\end{align}
Here we denote:
\begin{align*}
&L_2(\tau)=\frac1{2}\sum_{i\in\{1,3\}}\frac{1}{{\sigma_v}_i^2}\left[q_i(\tau)-\frac1{2}\omega_0^2\,\tilde{x}_2(\tau)\right]^2,\\
&\mathcal{D}_0\mu(\tau)=\prod_{\tau}\prod_{i\in\{1,3\}}\sqrt{\frac{\rd\tau}{2\piup}}\frac{\rd{q_i}(\tau)}{{\sigma_v}_i}.
\end{align*}   
We reduce the resulting path integral \eqref{Kxv4} to Gaussian form by a change of variables. Indeed, the solution $\tilde{x}_2(\tau)$~\eqref{sol:x2a} contains a linear dependence on the integration variables. Therefore, we carry out the linear transformation:
\begin{align}\label{exch:eta}
	\eta_1(\tau)=q_1(\tau)\nonumber-\frac1{4}\omega_0^4\int_{t_0}^{\tau} \overline{G}_1(\tau-\tau')\, [q_1(\tau')+q_3(\tau')]\,\rd\tau',\\
	\eta_3(\tau)=q_3(\tau)-\frac1{4}\omega_0^4\int_{t_0}^{\tau} \overline{G}_1(\tau-\tau')\,[q_1(\tau')+q_3(\tau')]\,\rd\tau'.
\end{align}   
The above transformations are Volterra integral equations, so for the solution, we make use of the Laplace transform
\begin{equation*}
	F(s) = \int_{0}^{\infty} f(\tau)\, \re^{-s\tau}\, \rd\tau,
\end{equation*}
which we apply to the system of equations \eqref{exch:eta}. After algebraic transformations, for the Laplace transforms of the variables, we obtain:
\begin{align}\label{sol:qi}
	q_i(s)&=\eta_i(s)+R(s)\left[\eta_1(s)+\eta_3(s)\right],\quad i\in\{1,3\},\nonumber\\
	R(s)&=\frac{\omega_0^4}{2}\cdotp\frac{\overline{G}_1(s)}{2-\omega_0^4\cdotp\overline{G}_1(s)},\nonumber\\
	\overline{G}_1(s)&=\frac{1}{\big(s^2+\omega_0^2\big) \big[\Delta ^2+(\beta +s)^2\big]}.
\end{align}   
It is not difficult to prove that the Jacobian of the change of variables in the path integral \eqref{exch:eta} is equal to 1.
For the originals of the variables, we write:
\begin{align*}
	q_i(\tau)=\eta_i(\tau)+\int_{t_0}^{\tau}R(\tau-\tau')\left[\eta_1(\tau')+\eta_3(\tau')\right]\rd\tau',\quad i\in\{1,3\},
\end{align*}
where $R(\tau)$ denotes the original corresponding to the Laplace transform $R(s)$ \eqref{sol:qi}.
We write the solutions of the equations of motion of the particles \eqref{sol:xi}, \eqref{sol:x2a} in terms of the variables $\eta_1(\tau)$, $\eta_3(\tau)$:
\begin{align*}
	\tilde{x}_2(\tau)& ={{\tilde{x}_2}{}}_0(\tau)+ \frac{2}{\omega_0^2}\int_{t_0}^{\tau} R(\tau-\tau')\,[\eta_1(\tau')+\eta_3(\tau')]\,\rd\tau',\nonumber\\
	\tilde{v}_2(\tau)&=\dot{\tilde{x}}_2(\tau),\nonumber\\
	x_i(\tau)&={x_i}_0(\tau)+\int_{t_0}^{\tau}G_1(\tau-\tau')\eta_i(\tau')+\int_{t_0}^{\tau}(G_1*R)(\tau-\tau')[\eta_1(\tau')+\eta_3(\tau')]\rd\tau',\nonumber\\
	v_i(\tau)&=\dot{x}_i(\tau),\quad i\in\{1,3\}. 
\end{align*}
Here, we introduce the notation for the convolution of functions $(G_1*R)(\tau)=\int_{t_0}^{\tau}G_1(\tau-\tau')R(\tau')\rd\tau'$. As a result, for the conditional probability density, we obtain
  \begin{align*}
  	K(\mathbf{x},\mathbf{v},t)=&\int \mathcal{D}_0\mu(\tau)\exp\left[-\int_{t_0}^{t}L_2(\tau)\rd\tau\right]
  	\left[\prod_{i=\{1,3\}}\delta(x_i-x_i(t))\delta\big(v_i-v_i(t)\big)\right] \nonumber\\
  	&\times\delta\big(x_2-\tilde{x}_2(t)\big)\delta\big(v_2-\tilde{v}_2(t)\big).
  \end{align*} 
Here we denote:
\begin{align*}
	&L_2(\tau)=\frac1{2}\sum_{i\in\{1,3\}}\frac{1}{{\sigma_v}_i^2}\left[\eta_i(\tau)-\frac1{2}\omega_0^2\,{{\tilde{x}_2}{}}_0(\tau)\right]^2,\\
	&\mathcal{D}_0\mu(\tau)=\prod_{\tau}\prod_{i\in\{1,3\}}\sqrt{\frac{\rd\tau}{2\piup}}\frac{\rd{\eta_i}(\tau)}{{\sigma_v}_i}.
\end{align*} 
The product of delta functions contains the above solutions for the coordinates and velocities of the particles expressed in terms of the variables $\eta_1(\tau)$, $\eta_3(\tau)$.
We also carry out a shift of the variables $\eta_i(\tau)\rightarrow \eta_i(\tau)+\frac1{2}\omega_0^2\,{{\tilde{x}_2}{}}_0(\tau)$, ${i\in\{1,3\}}$, and write the conditional probability density in the form    
  \begin{align}\label{Keta}
	K(\mathbf{x},\mathbf{v},t)=&\int \mathcal{D}_0\mu(\tau)\exp\left[-\int_{t_0}^{t}L_2(\tau)\rd\tau\right]
	\left[\prod_{i=\{1,3\}}\delta\big(\Delta x_i(t)-x_i(t)\big)\delta\big(\Delta v_i(t)-v_i(t)\big)\right]\nonumber\\
	&\times\delta\big(\Delta x_2(t)-\tilde{x}_2(t)\big)\delta\big(\Delta v_2(t)-\tilde{v}_2(t)\big).
\end{align} 
Here, the following quantities are denoted:
\begin{align}\label{L2Delta}
	L_2(\tau)&=\frac1{2}\sum_{i\in\{1,3\}}\frac{\eta_i(\tau)^2}{{\sigma_v}_i^2},\nonumber\\
	\Delta x_i(t)&= x_i-{x_i}_0(t)-\frac1{2}\omega_0^2\,\int_{t_0}^{t}\big[G_1(t-\tau)+2(G_1*R)(t-\tau)\big]{{\tilde{x}_2}{}}_0(\tau)\,\rd\tau,\nonumber\\
	\Delta v_i(t)& = v_i-{{\dot{x}_i}{}}_0(t)-\frac1{2}\omega_0^2\,\int_{t_0}^{t}\big[\dot{G}_1(t-\tau)+2(\dot{G}_1*R)(t-\tau)\big]{{\tilde{x}_2}{}}_0(\tau)\,\rd\tau,\quad i\in\{1,3\},\nonumber\\
	\Delta x_2(t)& =x_2-{{\tilde{x}_2}{}}_0(t)- 2\int_{t_0}^{t} R(t-\tau){{\tilde{x}_2}{}}_0(\tau)\,\rd\tau,\nonumber\\
	\Delta v_2(t)& =v_2-{\dot{\tilde{x}}_2{}}_0(t)- 2\int_{t_0}^{t} \dot{R}(t-\tau){{\tilde{x}_2}{}}_0(\tau)\,\rd\tau.
\end{align} 
Accordingly, the influence of the Gaussian fields on the dynamical variables of the particles is determined by the expressions:
\begin{align}\label{eqXV}
	\tilde{x}_2(t)& =\frac{2}{\omega_0^2}\int_{t_0}^{t} R(t-\tau)\,[\eta_1(\tau)+\eta_3(\tau)]\,\rd\tau,\nonumber\\
	\tilde{v}_2(t)&=\frac{2}{\omega_0^2}\int_{t_0}^{t} \dot{R}(t-\tau)\,[\eta_1(\tau)+\eta_3(\tau)]\,\rd\tau,\nonumber\\
	x_i(t)&=\int_{t_0}^{t}G_1(t-\tau)\eta_i(\tau)+\int_{t_0}^{t}(G_1*R)(t-\tau)[\eta_1(\tau)+\eta_3(\tau)]\,\rd\tau,\nonumber\\
	v_i(t)&=\int_{t_0}^{t}\dot{G}_1(t-\tau)\eta_i(\tau)+\int_{t_0}^{t}(\dot{G}_1*R)(t-\tau)[\eta_1(\tau)+\eta_3(\tau)]\,\rd\tau,\quad i\in\{1,3\}. 
\end{align}
Thus, we have obtained a Gaussian path integral, where the Gaussian variables enter the expressions~\eqref{eqXV}, which are the arguments of the delta functions in the formula for the conditional probability density~\eqref{Keta}. The dependence on the initial conditions of the chain particles is contained in formulas~\eqref{L2Delta}.

As we noted earlier, for the particles $(1, 3)$, which are in the TBs, the conditions of the fluctuation-dissipation theorem hold, which relates the variance of the thermal fluctuations and the coefficient of thermal friction, namely:
\begin{equation*}
	{\sigma_v}_i=2\sqrt{\frac{\beta k_{\rm B} T_i}{m}},\quad i\in\{1,3\}. 
\end{equation*}
Here, $k_{\rm B}$ is the Boltzmann constant, and $T_i$ are the temperatures of the TBs.

\subsection{Covariance matrix}

The obvious direct calculation of Gaussian path integrals is to use the Fourier integral representation for the delta functions, after which the calculation of the path integrals becomes elementary. However, due to a certain cumbersomeness of the expressions, we organize the notation of the quantities for the particle variables. In particular, for the variables of the Fourier integrals, we define the vector:
\begin{equation*}
	\mathbf{z}=\{k_1, k_2,k_3,\kappa_4,\kappa_5,\kappa_6\}.
\end{equation*} 
Here, $\{k_1, k_2,k_3\}$ correspond to the coordinates of the particles, and $\{\kappa_4,\kappa_5,\kappa_6\}$ correspond to the velocities. We also introduce the notation for the vectors associated with the particle variables:
\begin{align}\label{Delta:xi}
	\mathbf{\xi}(t)&=\{x_1(t), \tilde{x}_2(t),x_3(t),v_1(t), \tilde{v}_2(t),v_3(t)\},\nonumber\\
	\mathbf{\Delta\xi}(t)&=\{\Delta x_1(t), \Delta x_2(t),\Delta x_3(t),\Delta v_1(t), \Delta v_2(t),\Delta v_3(t)\}.
\end{align}
We write the conditional probability density \eqref{Keta} in the form
 \begin{align*}
	K(\mathbf{x},\mathbf{v},t)=\int_{-\infty}^{\infty}\frac{\rd^6\mathbf{z}}{(2\piup)^6}\exp\big[\ri\,\mathbf{z}\cdot \mathbf{\Delta\xi}^{T}(t)\big]\int \mathcal{D}_0\mu(\tau)\exp\left[-\frac1{2}\int_{t_0}^{t}\sum_{i\in\{1,3\}}\frac{\eta_i(\tau)^2}{{\sigma_v}_i^2}\rd\tau\right]\exp\big[\ri\,\mathbf{z}\cdot \mathbf{\xi}^{T}(t)\big].
\end{align*}
Here, the symbol $(\dots)^T$ denotes transposition and defines a column vector, since we specify vectors as row vectors. Next, on the basis of \eqref{eqXV}, we write $\mathbf{\xi}(t)$ in the form
\begin{equation*}
	\mathbf{\xi}(t)=\int_{t_0}^{t}\mathbf{\xi}^{(1)}(\tau)\eta_1(\tau)\rd\tau+\int_{t_0}^{t}\mathbf{\xi}^{(3)}(\tau)\eta_3(\tau)\rd\tau.
\end{equation*}
Here, the components of the vectors $\mathbf{\xi}_1(\tau)$ and $\mathbf{\xi}_3(\tau)$ are determined on the basis of expressions \eqref{eqXV}, in particular:
\begin{align}\label {l:xi}
	\mathbf{\xi}^{(1)}_1(\tau) &=G_1(t-\tau)+(G_1*R)(t-\tau),\nonumber\\
	\mathbf{\xi}^{(1)}_2(\tau) &=\frac{2}{\omega_0^2}R(t-\tau),\,\nonumber\\
	\mathbf{\xi}^{(1)}_3(\tau) &=(G_1*R)(t-\tau),\nonumber\\
	\mathbf{\xi}^{(1)}_4(\tau) &= \dot{G}_1(t-\tau)+(\dot{G}_1*R)(t-\tau),\nonumber\\
	\mathbf{\xi}^{(1)}_5(\tau) &= \frac{2}{\omega_0^2}\dot{R}(t-\tau),\,\nonumber\\
	\mathbf{\xi}^{(1)}_6(\tau) &= (\dot{G}_1*R)(t-\tau).
\end{align}      
From expressions \eqref{eqXV} it is also easy to see that the components of the vector $\mathbf{\xi}^{(3)}(\tau)$ are obtained from $\mathbf{\xi}^{(1)}(\tau)$ by permuting the components $1\leftrightarrow 3$ and $4\leftrightarrow 6$.

After calculating the path integrals for the conditional probability density, we obtain the expression   
\begin{align}\label{Kzz}
	K(\mathbf{x},\mathbf{v},t)=&\int_{-\infty}^{\infty}\frac{\rd^6\mathbf{z}}{(2\piup)^6}\exp\left[\ri\,\mathbf{z}\cdot \mathbf{\Delta\xi}^{T}(t)\right]\exp\left\{-2\frac{k_{\rm B} T_1}{m} \beta \int_{t_0}^{t} \Big[\mathbf{z}\cdot {\mathbf{\xi}^{(1)}}^{T}(\tau)\Big]^2\rd\tau\right\} \nonumber\\
	&\times\exp\left\{-2\frac{k_{\rm B} T_3}{m}\beta \int_{t_0}^{t} \Big[\mathbf{z}\cdot {\mathbf{\xi}^{(3)}}^{T}(\tau)\Big]^2\rd\tau\right\}.
\end{align}
Let us make use of the property of the outer product of vectors:
\begin{equation*}
	\left[\mathbf{z}\cdot {\mathbf{\xi}^{(1)}}^{T}(\tau)\right]^2=\mathbf{z}\big({\mathbf{\xi}^{(1)}}(\tau)\otimes{\mathbf{\xi}^{(1)}}(\tau)\big)\mathbf{z}^T=
	\mathbf{z}\big({\mathbf{\xi}^{(1)}}^T(\tau)\cdot{\mathbf{\xi}^{(1)}}(\tau)\big)\mathbf{z}^T.
\end{equation*}
Thus, the outer product of the vectors ${\mathbf{\xi}^{(1)}}(\tau)\otimes{\mathbf{\xi}^{(1)}}(\tau)$ defines a square matrix of size $6\times6$. Taking the above into account, we represent the expression for the conditional probability density \eqref{Kzz} in the form   
\begin{align*}
	K(\mathbf{x},\mathbf{v},t)=\int_{-\infty}^{\infty}\frac{\rd^6\mathbf{z}}{(2\piup)^6}\exp\big[\ri\,\mathbf{z}\cdot \mathbf{\Delta\xi}^{T}(t)\big]\exp\left[-\frac1{2}\mathbf{z}\cdot\Sigma(t)\cdot\mathbf{z}^T\right].
\end{align*}
Here, $\Sigma(t)$ has the meaning of the correlation matrix, which is defined by the expression:
\begin{align*}
	\Sigma(t)&=\frac{k_{\rm B} T_1}{m} M^{(1)}(t)+\frac{k_{\rm B} T_3}{m} M^{(3)}(t),\nonumber\\
	M^{(i)}(t)&=4\beta \int_{t_0}^t {\mathbf{\xi}^{(i)}}^T(\tau)\cdot{\mathbf{\xi}^{(i)}}(\tau)\,\rd\tau, \quad i\in\{1,3\}.
\end{align*}
The matrix $M^{(1)}$ is symmetric. Therefore, it is determined by 21 distinct elements. The matrix $M^{(3)}$ is found directly on the basis of $M^{(1)}$ by permuting in it the rows $1\leftrightarrow 3$ and $4\leftrightarrow 6$ and the columns $1\leftrightarrow 3$ and $4\leftrightarrow 6$. This property follows directly from the relation between the vectors $\mathbf{\xi}^{(1)}(\tau)$ and $\mathbf{\xi}^{(3)}(\tau)$.
\par Obviously, the analytical calculation of the correlation matrix for an arbitrary moment of time $t$ is complicated. Indeed, the components of the vector \eqref{l:xi} contain the function $R(\tau)$, for which only the Laplace transform is known, which is a rational fraction with a fourth-degree polynomial in the denominator \eqref{sol:qi}. Analytical expressions can be obtained in the limit $t \rightarrow\infty$, where, for calculating the integrals over the time variable, one can make use of Parseval's equality and other properties of the Laplace transform.

\subsubsection{Covariance matrix for $t\rightarrow\infty$}

In the calculation of the matrix elements of the correlation matrix, integrals of the type arise
\begin{equation}\label{asymp}
	\int_{t_0}^{t} F_1(t-\tau)F_2(t-\tau)\rd\tau \xrightarrow[t\to \infty]{}{\int_{0}^{\infty} F_1(\tau)F_2(\tau)\rd\tau}. 
\end{equation}
The functions $F_1(\tau)$, $F_2(\tau)$ decay exponentially for large $t$, so the integrals on the right-hand side of~\eqref{asymp} exist.
We introduce the notation for the correlation matrix for $t\to \infty$
\begin{equation*}
	\Sigma^{\infty}=\lim_{t\to\infty}\Sigma(t).
\end{equation*}
Then, for example, for the matrix element $\Sigma^{\infty}_{1,1}$ we obtain    
\begin{equation*}
	\Sigma^{\infty}_{1,1}=\frac{k_{\rm B} T_1}{m} \lim_{t\to\infty}M^{(1)}_{1,1}(t)+\frac{k_{\rm B} T_3}{m} \lim_{t\to\infty} M^{(3)}_{1,1}(t).
\end{equation*}
The matrix element, according to the symmetry properties, is equal to $M^{(3)}_{1,1}(t)=M^{(1)}_{3,3}(t)$, therefore
\begin{equation*}
	\Sigma^{\infty}_{1,1}=\frac{k_{\rm B} T_1}{m} \lim_{t\to\infty}M^{(1)}_{1,1}(t)+\frac{k_{\rm B} T_3}{m} \lim_{t\to\infty} M^{(1)}_{3,3}(t).
\end{equation*}
On the basis of the components of the vector $\mathbf{\xi}^{(1)}$ \eqref{l:xi} we obtain
\begin{align*}
\lim_{t\to\infty}M^{(1)}_{1,1}(t)= &\,\, 4\beta\int_0^{\infty}[G_1(\tau)+(G_1*R)(\tau)]^2\rd\tau,\\
\lim_{t\to\infty}M^{(1)}_{3,3}(t)= &\,\, 4\beta\int_0^{\infty}(G_1*R)(\tau)^2\rd\tau.
\end{align*}
Using the function $G_1(\tau)$ \eqref{sol:xi} and the Laplace transform for $R(\tau)$ \eqref{sol:qi}, the properties of the Laplace transform, as well as computer algebra, we obtain:
\begin{align*}
	\lim_{t\to\infty}M^{(1)}_{1,1}(t)=&\,\,\frac1{\omega_0^2}\left(\frac{17}{12}-\frac1{2X}-\frac1{6Y}\right),\\
	\lim_{t\to\infty}M^{(1)}_{3,3}(t)=&\,\,\frac1{\omega_0^2}\left(\frac{1}{12}+\frac1{2X}+\frac1{6Y}\right),
\end{align*}
 where we denote $X=1+8 x^2$, $Y=1+24 x^2$, $x={\beta}/{\omega_0}$.
 As a result, for the matrix element we obtain
\begin{equation*}
	\Sigma^{\infty}_{1,1}=\frac{k_{\rm B} T_1}{m} \frac1{\omega_0^2}\Big(\frac{17}{12}-\frac1{2X}-\frac1{6Y}\Big)+\frac{k_{\rm B} T_3}{m} \frac1{\omega_0^2}\Big(\frac{1}{12}+\frac1{2X}+\frac1{6Y}\Big).
\end{equation*}
We also write the matrix element $\Sigma^{\infty}_{1,1}$ in a symmetric form
\begin{equation*}
	\Sigma^{\infty}_{1,1}=\frac{k_{\rm B}}{m}\frac{T_1+T_3}{2}\cdot\frac3{2\omega_0^2}+\frac{k_{\rm B}}{m}\frac{T_1-T_3}{2}\cdot\frac1{\omega_0^2}\Big(\frac43-\frac1{3Y}-\frac1X\Big).
\end{equation*}
The correlation matrix given in Appendix has the same structure. This property of the correlation matrix was noted in references~\cite{Wu22, Thom25, Tu25}.
We also note that in the limit $t\to\infty$, for the vector $\mathbf{\Delta\xi}(t)$ \eqref{Delta:xi} we obtain
\begin{equation*}
	\lim_{t\to\infty}\mathbf{\Delta\xi}(t)=(x_1, x_2, x_3,v_1,v_2,v_3).
\end{equation*}
That is, the system ``forgets'' the initial conditions, and for $T_1=T_3=T$ it goes over into an equilibrium state with the Gibbs distribution. In the case $T_1\neq T_3$, the system is in a nonequilibrium steady state, which is accompanied by the transfer of heat from the hotter TB.

\section*{Conclusions}
	
The path integral method is applied to the study of minimal models of statistical mechanics -- chains of interacting particles whose ends are in TBs. In the case of harmonic oscillators, the system of Langevin equations is linear, so the Lyapunov equation method is effective for the correlation matrix. The correlation matrix makes it possible to construct the distribution functions of the coordinates and velocities of the particles, as well as other statistical and thermodynamic properties of the system. In the case of nonlinear terms in the Langevin equation, the Lyapunov method is not applicable, so it is important to consider other research methods.
\par The path integral method is quite effective in studying systems of SDEs; it allows one to determine the conditional probability density of the distribution of the variables of an SDE system. In the present work, the path integral method developed for general SDE systems is modified for a chain of interacting particles in a TB. An expression is obtained for the conditional probability density of the system. The method is demonstrated using the example of a chain of three particles; the conditional probability density is found, which is determined by the correlation matrix. The correlation matrix is analytically calculated for $t\to\infty$ and written as the sum of two terms, one of which is ``symmetric'' and the other ``antisymmetric'' with respect to the TB temperatures. Such a structure of the correlation matrix is consistent with the results of other works \cite{Thom25, Tu25, Wu22}. The symmetric part of the correlation matrix for equal TB temperatures describes an equilibrium state and determines the Gibbs distribution of the system; for different TB temperatures, a nonequilibrium steady state is established in the system.                 

\section*{Appendix}
\label{Appendix}		

The correlation matrix can be represented as the sum of two components, where $\Sigma^{\infty}_A=0$ for $T_1=T_3=T$, and $\Sigma^{\infty}_S$ is equal to the equilibrium correlation matrix for the temperature $T$,
\begin{equation*}
\Sigma^{\infty}=\Sigma^{\infty}_S+\Sigma^{\infty}_A,	
\end{equation*}
where the components of the matrix are equal to:
\begin{equation*}
\Sigma^{\infty}_S=\frac{k_{\rm B}(T_1+T_3)}{2m}
\begin{pmatrix}
	\dfrac3{2\omega_0^2} & \dfrac1{\omega_0^2} & \dfrac1{2\omega_0^2} & 0 & 0 & 0 \\[8pt]
	\dfrac1{\omega_0^2} & \dfrac2{\omega_0^2} & \dfrac1{\omega_0^2} & 0 & 0 & 0 \\[8pt]
	\dfrac1{2\omega_0^2} & \dfrac1{\omega_0^2} & \dfrac3{2\omega_0^2} & 0 & 0 & 0 \\[8pt]
	0 & 0 & 0 & 1 & 0 & 0 \\[8pt]
	0 & 0 & 0 & 0 & 1 & 0 \\[8pt]
	0 & 0 & 0 & 0 & 0 & 1
\end{pmatrix},
\end{equation*}
\begin{equation*}
\resizebox{0.97\linewidth}{!}{$
	\Sigma^{\infty}_A=\frac{k_{\rm B}(T_1-T_3)}{2m}
	\begin{pmatrix}
		\dfrac1{\omega_0^2}\Big(\dfrac43-\dfrac1{3Y}-\dfrac1X\Big) &
		\dfrac1{\omega_0^2}\Big(\dfrac23+\dfrac1{3Y}-\dfrac1X\Big) &
		0 &
		0 &
		\dfrac{2x}{\omega_0}\Big(\dfrac1Y+\dfrac1X\Big) &
		\dfrac{2x}{\omega_0}\Big(\dfrac1X-\dfrac1Y\Big) \\[10pt]
		\dfrac1{\omega_0^2}\Big(\dfrac23+\dfrac1{3Y}-\dfrac1X\Big) &
		0 &
		\dfrac1{\omega_0^2}\Big(-\dfrac23-\dfrac1{3Y}+\dfrac1X\Big) &
		-\dfrac{2x}{\omega_0}\Big(\dfrac1Y+\dfrac1X\Big) &
		0 &
		\dfrac{2x}{\omega_0}\Big(\dfrac1Y+\dfrac1X\Big) \\[10pt]
		0 &
		\dfrac1{\omega_0^2}\Big(-\dfrac23-\dfrac1{3Y}+\dfrac1X\Big) &
		\dfrac1{\omega_0^2}\Big(-\dfrac43+\dfrac1{3Y}+\dfrac1X\Big) &
		\dfrac{2x}{\omega_0}\Big(\dfrac1Y-\dfrac1X\Big) &
		-\dfrac{2x}{\omega_0}\Big(\dfrac1Y+\dfrac1X\Big) &
		0 \\[10pt]
		0 &
		-\dfrac{2x}{\omega_0}\Big(\dfrac1Y+\dfrac1X\Big) &
		\dfrac{2x}{\omega_0}\Big(\dfrac1Y-\dfrac1X\Big) &
		1-\dfrac1{2Y}-\dfrac1{2X} &
		\dfrac1{2Y}-\dfrac1{2X} &
		0 \\[10pt]
		\dfrac{2x}{\omega_0}\Big(\dfrac1Y+\dfrac1X\Big) &
		0 &
		-\dfrac{2x}{\omega_0}\Big(\dfrac1Y+\dfrac1X\Big) &
		\dfrac1{2Y}-\dfrac1{2X} &
		0 &
		\dfrac1{2X}-\dfrac1{2Y} \\[10pt]
		\dfrac{2x}{\omega_0}\Big(\dfrac1X-\dfrac1Y\Big) &
		\dfrac{2x}{\omega_0}\Big(\dfrac1Y+\dfrac1X\Big) &
		0 &
		0 &
		\dfrac1{2X}-\dfrac1{2Y} &
		-1+\dfrac1{2Y}+\dfrac1{2X}
	\end{pmatrix}
	$}.
\end{equation*}

\ukrainianpart

\title{Метод функціонального інтегрування в моделі ланцюжка частинок в тепловому резервуарі}
\author{В.\,С.\,Янішевський}
\address{Національний університет ``Львівська політехніка'', вул. С. Бандери, 12, 79013, Львів, Україна
}

\makeukrtitle

\begin{abstract}
	\tolerance=3000%
	Метод функціонального інтегрування застосований до дослідження одновимірних ланцюжків частинок в теплових резервуарах. Отримано вираз для густини умовної ймовірності змінних частинок ланцюжка у вигляді функціонального інтегралу за змінними частинок теплових резервуарів. На прикладі гармонічного ланцюжка трьох частинок знайдена коваріаційна матриця системи. В границі великого часу кореляційна матриця записана сумою двох доданків, перший з яких симетричний щодо температур резервуарів, другий антисиметричний, що узгоджується з результатами інших робіт. Для однакових температур симетричний доданок визначає рівноважний розподіл Гіббса в системі, для різних температур має місце нерівноважний стаціонарний стан. 
	
\end{abstract}


\begin{thebibliography}{10}
%1
	\bibitem{Rous53}
	Rouse P.~E.,  J. Chem. Phys., 1953, \textbf{21}, No.~7, 1272--1280, \doi{10.1063/1.1699180}.
%2
	\bibitem{Leb99}
	Lebowitz L., Spohn H.,  J. Stat. Phys., 1999, \textbf{95}, 333--365, \doi{10.1023/A:1004589714161}.
%3
	\bibitem{Tom06}
 	Tom\'{e} T.,  Braz. J. Phys., 2006, \textbf{36}, No.~4a,  1285--1289, \doi{10.1590/S0103-97332006000700029}.
%4 	
	\bibitem{Verl14}
	 Verley G., Esposito M., Willaert T., Van den Broeck C.,  Nat. Commun., 2014, \textbf{5}, 4721--4726,\\ \doi{10.1038/ncomms5721}.
%5	
    \bibitem{Risk89}
    Risken~H., The Fokker-Planck Equation: Methods of Solution and Applications,
    Springer Series in Synergetics, Vol.~18, Springer Berlin Heidelberg, Berlin,
    Heidelberg, second edn., 1996, \doi{10.1007/978-3-642-61544-3}.
%6    
	\bibitem{Gard85}
	Gardiner~C.~W., Handbook of Stochastic Methods for Physics, Chemistry and the
	Natural Sciences, Springer Series in Synergetics, Vol.~13, Springer Berlin
	Heidelberg, Berlin, Heidelberg, 1985.%, \doi{10.1007/978-3-662-02452-2}.
%7	
	\bibitem{Seif12}
	Seifert U.,  Rep. Prog. Phys., 2012, \textbf{75}, No.~12, 126001,  \doi{10.1088/0034-4885/75/12/126001}.
%8	
	\bibitem{Bar15}
	Barato~A.~C., Seifert~U.,  Phys. Rev. Lett., 2015, \textbf{114}, 158101, \doi{10.1103/PhysRevLett.114.158101}.
%9	
	\bibitem{Thom25}
    Thomas~J.~E., Johal R.~S., Preprint \arxiv{2510.13453}, 2025.
%10	
	\bibitem{Tu25}
	Tu~Z.~C.,  Phys. Rev. E, 2025, \textbf{111}, 044132, \doi{10.1103/PhysRevE.111.044132}.
%11	
	\bibitem{Wu22}
	Wu~W., Wang J.,  J. Phys. Chem. B, 2022, \textbf{126}, No. 40, 7883--7894, \doi{10.1021/acs.jpcb.2c04564}.
%12	
	\bibitem{Mats70}
	 Matsuda H., Ishii K., Prog. Theor. Phys. Suppl., 1970, \textbf{45}, 56--86, \doi{10.1143/PTPS.45.56}.
%13	
    \bibitem{Yous26}
	 Braumann C.~A., Introduction to Stochastic Differential Equations with Applications to Modelling in Biology and Finance, John Wiley \& Sons Ltd, 2019,  \doi{10.1002/9781119166092}.
%14	
	\bibitem{Brau19}
    Yousefi~M.~A., Monajjemi~M., Mirabedini~S.~J., Zaghari~N., Mollaamin~F., AppliedMath, 2026, \textbf{6}, No.~8, 127, \doi{10.3390/appliedmath6080127}.
%15    
	\bibitem{Corn26}
	 {Cornejo-Olea}~G., Buvinic~L., Darbon~J., Erban~R., Ravasio~A., Matzavinos~A.,
	 J. R. Soc. Interface, 2026, \textbf{23}, No. 245, 20251360,
	 \doi{10.1098/rsif.2025.1360}.
%16	
	\bibitem{Yan25}
	Yanishevskyi~V.~S., Math. Model. Comput., 2025, \textbf{12}, No. 4, 1341--1356, \doi{10.23939/mmc2025.04.1341}.
%17	
	\bibitem{Blaz97}
    Blazhievsky L.~F., J. Phys. Stud., 1997, \textbf{1}, No. 3, 356--361, \doi{10.30970/jps.01.356}, (in Ukrainian).
		
	
\end{thebibliography}
\end{document}